# How Does AI-Empowered Socratic Questioning Influence Students’ Trust and Reliance?

**Sihan SUN[*], Yankun MA, Zhihao CUI, Ying ZHANG & Shurui BAI**
*Department of Mathematics and Information Technology,*
*The Education University of Hong Kong, Hong Kong*
*sihansun@s.eduhk.hk

**Abstract:** Many students’ blind trust in generative AI has raised concerns about over-reliance and cognitive offloading in AI-assisted learning. This study distinguishes between destructive trust and critical trust. Destructive trust refers to trusting AI primarily for its convenience, efficiency, or apparent effectiveness, which may lead to overreliance and adverse learning outcomes. Critical trust, in contrast, involves careful evaluation, awareness of AI limitations, and a balance between confidence and questioning. We developed a Socratic Questioning AI Agent that defers direct answers and engages students through six types of Socratic questions to explore whether this approach can promote critical trust. We examined how 40 postgraduate students used and responded to the designed agent. Self-reported questionnaire results showed an increasing trend in trust, a significant decrease in perceived ease of use, and no significant change in reliance. Further analysis of students’ reflective writing revealed active cognitive engagement while using the agent, consistent with critical rather than destructive trust. These findings suggest that the pedagogical design may reshape the typical relationship between trust and reliance in AI-assisted learning.

## 1. Introduction

Trust in AI refers to learners’ willingness to accept, use, and rely on AI-generated suggestions or outputs when completing learning tasks (Glikson & Woolley, 2020). As generative artificial intelligence (GenAI) becomes increasingly integrated into education, students’ trust in AI has generally increased (Pitts et al., 2026; Klingbeil et al., 2024). However, existing research shows such trust is often associated with over-reliance on AI-generated outputs, cognitive offloading (Gerlich, 2025), and reduced critical thinking (Pitts et al., 2026; Kulal, 2025).

One reason for this growing trust is that GenAI tools are perceived as convenient and useful for improving task performance (Zhai et al., 2021; Kulal, 2025). They provide faster responses, generate higher-quality outputs, and reduce the effort required to complete learning tasks, encouraging frequent use for efficiency (Firat, 2023). We refer to this form of trust as destructive trust because it is based primarily on habitual use and perceived efficiency rather than careful evaluation of AI reasoning, evidence, or limitations.

Trust, however, can also develop through a more critical and reflective process. Rather than passively accepting information, individuals may examine its reasons, evidence, assumptions, and limitations. For example, learners may trust a teacher, peer, or information source because they have considered whether the claim is logically coherent, evidence-based, and open to questioning (Kazepides, 2012; Paul & Elder, 2019). Drawing on Mattison et al. (2026), we refer to this as critical trust. Critical trust describes a calibrated and reflective stance that combines informed confidence with disciplined scepticism. In GenAI use, this concept can be applied to describe trust grounded not in convenience or passive acceptance, but in active evaluation of AI-generated outputs and awareness of their limitations.

The Socratic method may support critical trust by prompting learners to examine assumptions, justify claims, follow logical reasoning and identify six types of Socratic questions (Paul & Elder, 2019). Through such questioning, students may develop reasoned evaluation by examining logical coherence and evidence (Kazepides, 2012), while also becoming more aware of the limitations of AI-generated responses (Degen, 2025). Over time, this process of active questioning and verification may help students build critical trust.

Therefore, we designed a Socratic Questioning AI Agent for a Computational Thinking program (CT-SQAI Agent) to examine whether such an agent could promote critical trust and influence students’ reliance and cognitive processes. Rather than providing direct answers, the agent poses questions and offers personalised guidance throughout the learning process.

Based on the design of the agent, this study addresses the following research questions: (RQ1) What are students’ perceptions of the Socratic Questioning AI Agent in terms of trust, reliance, perceived usefulness, perceived ease of use, and creation of teaching materials? (RQ2) What is the effect of the agent on students’ learning performance? (RQ3) What cognitive processes are revealed by students’ reflective writing?

## 2. Related Work

### *2.1 Trust, Reliance, and Cognitive Engagement in AI-Enhanced Learning*

Trust in AI refers to users’ belief that an AI system is capable and useful (Glikson & Woolley, 2020), whereas reliance refers to behavioral use of AI outputs, such as accepting and following (Pitts et al., 2026). Thus, trust concerns beliefs, whereas reliance concerns their actions.

Appropriately calibrated trust can support productive AI use, excessive or uncritical trust may produce over-reliance, where students accept AI-generated outputs even when they are inaccurate or inappropriate (Pitts et al., 2026; Buçinca et al., 2021) and follow AI recommendations without sufficiently evaluating their accuracy, reasoning, or relevance (Klingbeil et al., 2024). Such over-reliance may also lead to cognitive offloading, in which students delegate mental work, such as reasoning or problem-solving, to AI rather than engaging in these processes independently (Risko & Gilbert, 2016; Gerlich, 2025).

We distinguish destructive trust, grounded in convenience, habitual use, or perceived system performance, from critical trust, which combines informed confidence with active questioning, verification, and awareness of limitations (Mattison et al., 2026). Thus, similar reported trust may reflect different levels of cognitive processing: destructive trust may reduce the effort of reasoning, whereas critical trust may encourage examination of the logic, evidence, and assumptions behind AI outputs.

### *2.2 Socratic questioning AI tools*

Socratic questioning can guide learners in clarifying ideas, examining assumptions, justifying claims, evaluating evidence, considering alternatives, and reflecting on implications (Paul & Elder, 2019), and has recently been implemented in technology-enhanced learning. For example, Chang et al. (2024) reported improved argumentative writing with Socratic prompts; Wu and Hu (2025) found improved summative outcomes using an AI-powered Socratic Playground for Learning (SPL); and Lee et al. (2026) reported higher cognitive engagement with a Socratic-enhanced ChatGPT system than with standard ChatGPT.

By withholding direct answers and asking learners to articulate reasoning, such designs may also encourage learners to evaluate AI-generated information rather than accept it passively (Degen, 2025). However, prior work has primarily examined performance or critical thinking as separate outcomes, while less is known about how students’ trust, reliance, and cognitive processes develop together when interacting with Socratic-questioning AI agents.

# 3. Methodology

## *3.1 Participants and Context*

The exploratory intervention was conducted in a postgraduate course on Coding and Computational Thinking at a university in Hong Kong. Sixty students (15 female and 45 male; age range 22-45) participated in the study. All participants provided informed consent. The course introduced computational thinking (CT) concepts and pedagogies for school-level coding and STEM education. Students were encouraged to use the CT-SQAI Agent while completing CT tasks and online worksheets. Forty students completed all pre- and post-measures and the final reflection and therefore formed the matched analytic sample.

## *3.2 Design of Socratic Questioning AI Agent*

The Computational Thinking Socratic Questioning AI Agent (CT-SQAI Agent) was drawn on the Socratic method (King, 1994; Overholser, 1993) and preserving productive cognitive effort (Sweller, 1988). The CT-SQAI Agent was implemented using Google Gemini 3 Flash Preview via OpenRouter, and the design follows a role, goal, resources and outcome structure (Favero et al., 2024). It comprised five modules: problem definition, decomposition, pattern recognition, abstraction, and algorithm design. The agent used six types of Socratic questioning proposed by Paul and Elder (2019), including clarification, probing assumptions, reasons and evidence, viewpoints and perspectives, probing implications and consequences, and questioning the question. Representative prompts included “What evidence supports that claim?”

Through a self-developed web interface (Fig. 1), students entered worksheet content, selected a CT stage, and asked questions. The system reads the current entries, generates targeted prompts and personalised guidance. Completing one stage will unlock the next. After the intervention, students need to respond to the prompt: “Please briefly reflect on your overall design process,” to document changes, reasoning, and insights through reflection-on-action (Hatton & Smith, 1995).

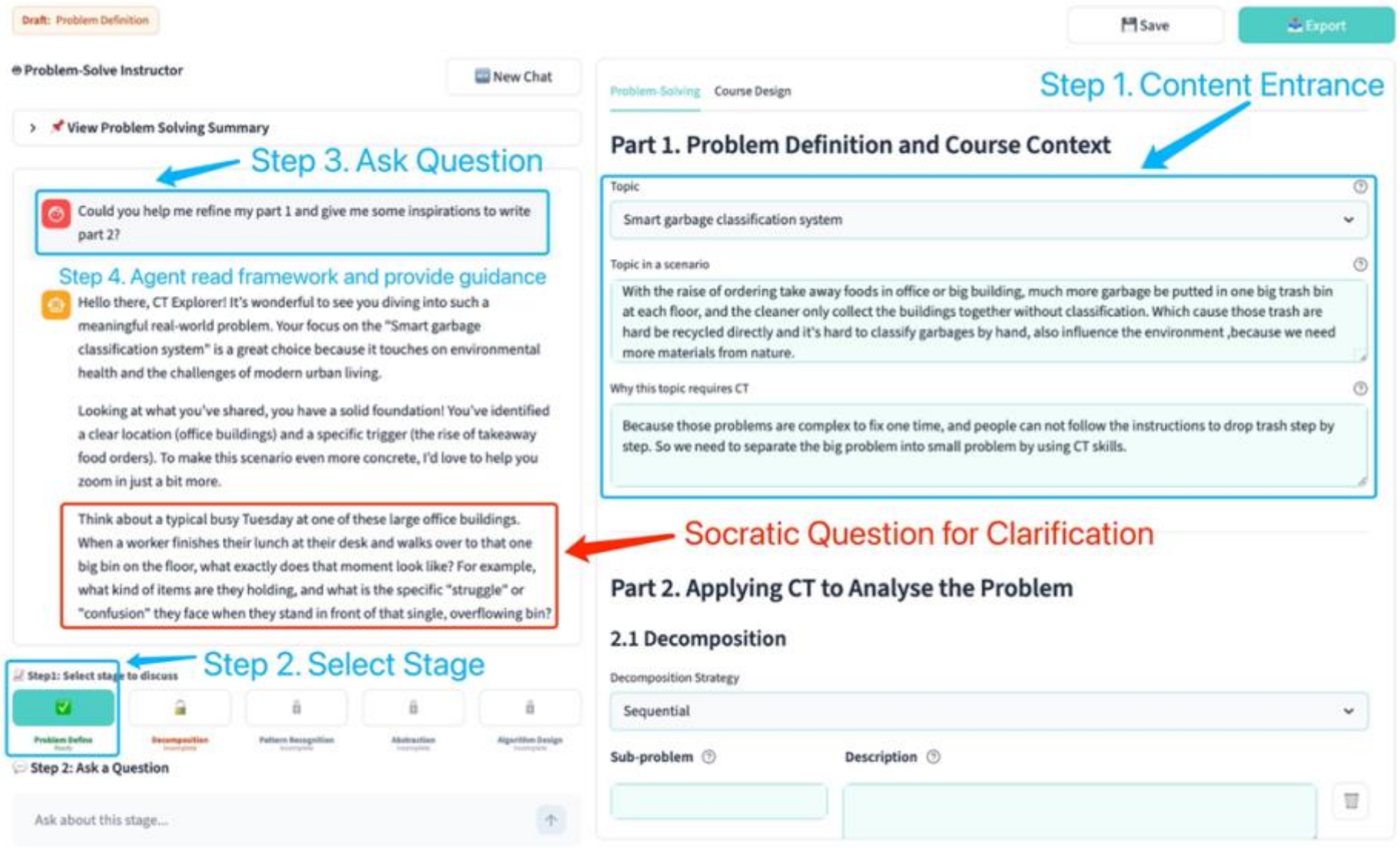

*Figure 1.* The Example of CT-SQAI Agent Intervention Steps

## *3.3 Data Collection and Analysis*

Pre- and post-surveys measured trust (5 items) and reliance (4; Wang et al., 2025), creation of teaching materials (5; Pérez-Montesdeoca et al., 2026), perceived usefulness (2) and perceived ease of use (2; Teo, 2011) on 7-point Likert scales. Sample item: I feel that my decision-making process with the Agent is reliable (Trust). The internal consistency coefficients for the pre- and post-surveys ranged from .740 to .977.

A self-developed CT test was used to measure students’ learning performance, and it included 10 closed-ended items, each scored as 1 = correct or 0 = incorrect. The pre-survey and pre-test were administered in Week 5 before students used the CT-SQAI Agent; the post-survey and post-test were administered in Week 13 after the eight-week intervention; and the final reflective writing was in Week 15.

Means, medians, and descriptive statistics were calculated first. Shapiro-Wilk tests indicated that trust and CT difference scores were normally distributed and paired-samples t-tests with Cohen’s d were therefore used for these outcomes. Wilcoxon signed-rank tests with r were used for the other survey dimensions.

Reflective writing was scored from 0 to 3 on three dimensions derived from Marzano’s New Taxonomy of Educational Objectives (Marzano & Kendall, 2006) and the ICAP framework (Chi & Wylie, 2014). Cognitive Depth progressed from no meaningful change, change with a simple reason, to multi-perspective or systemic reasoning. Human-AI Synergy progressed from no-interaction evidence, external evidence, and co-construct evidence to integrating evidence with shifts in assumptions or decisions. And Scope of Application progressed from no transfer to explicit reframing of broader pedagogical practice.

## 4. Results

Tables 1 and 2 summarize the pre-post results. Trust increased from $M = 4.89$ to 5.37, with a trend toward improvement ($p = .059$). Perceived ease of use decreased significantly ($p = .045$), whereas reliance, creation of teaching materials, and perceived usefulness did not change. CT test performance increased significantly from $M = 7.17$ to 8.00 ($p = .0076$). 22 students improved, 11 declined, and 7 remained unchanged.

Table 1. *Mean, SD, Wilcoxon Signed-Rank Test Results for Pre- and Post-Surveys (N = 40)*

| Dimension | Shapiro-Wilk p | Pre | | Post | | Wilcoxon p/ t-test p | Wilcoxon r/ Cohen’s d |
|---|---|---|---|---|---|---|---|
| | | Median/ Mean | Range/ SD | Median/ Mean | Range/ SD | | |
| Trust | .065 | 4.89 | 0.98 | 5.37 | 1.40 | .059 | 0.31 |
| Reliance | .001 | 5.50 | 3.50 | 5.75 | 6.00 | .648 | 0.08 |
| Creation of Tea-ching Materials | .007 | 5.90 | 4.00 | 5.60 | 6.00 | .464 | 0.13 |
| Perceived Usefulness | < .001 | 6.00 | 3.00 | 6.00 | 6.00 | .441 | 0.14 |
| Perceived Ease of Use | < .001 | 6.00 | 3.50 | 5.25 | 6.00 | .045* | 0.35 |

Note: $p^* < 0.05$. N = 40. Shapiro-Wilk p-values refer to the normality test of the difference scores (post-pre). For normally distributed difference scores (Trust: $p=.065$), a paired-samples t t-test was used. Cohen’s d is reported for the normally distributed variable (Trust). Values are Mean (SD) for normal data and Median (Range) for non-normal data.

Table 2. *Pre- and Post- Intervention Comparison of CT Test Scores (N = 40)*

| Dimension | Shapiro-Wilk p | Pre | | Post | | Wilcoxon p | Wilcoxon r | t-test p | Coden’s d |
|---|---|---|---|---|---|---|---|---|---|
| | | Mean | SD | Mean | SD | | | | |
| CT Test | .171 | 7.17 | 1.68 | 8.00 | 1.18 | .008** | .419 | .0076** | .569 |

Note: $p^{**} < 0.01$

Table 3. *Distribution of Scores across Three Dimensions of* Reflection

| Dimension | 0 pt | 1 pt | 2 pts | 3 pts |
|---|---|---|---|---|
| A. Cognitive Depth | 13 (32.5%) | 7 (17.5%) | 15 (37.5%) | 5 (12.5%) |
| B. Human-AI Synergy | 19 (47.5%) | 9 (22.5%) | 6 (15%) | 6 (15%) |
| C. Scope of Application | 24 (60%) | 7 (17.5%) | 7 (17.5%) | 2 (5%) |

Table 3 shows Cognitive Depth was most accessible, with 50% reaching Level 2 or above. Human-AI Synergy was uneven, whereas Scope of Application was most demanding.

## 5. Discussion and Conclusion

This study examined how a Socratic Questioning AI Agent influenced students’ perceptions, CT performance, and reflective cognitive processes. Trust showed an increasing trend, reliance remained unchanged, perceived ease of use decreased significantly, and CT performance improved, suggesting that the agent may support forms of critical trust.

A key finding is that increased trust did not correspond to increased reliance. Prior research often links greater AI trust with greater reliance, particularly when AI provides direct answers or recommendations (Pitts et al., 2026; Klingbeil et al., 2024). Here, the CT-SQAI Agent withheld direct answers and required students to interpret questions, reconsider assumptions, and decide for themselves. It may therefore have functioned as a pedagogical cognitive forcing mechanism, encouraging active thinking before accepting AI support (Buçinca et al., 2021). Perceived ease of use also decreased. Although ease of use is commonly associated with trust and AI adoption (AlAjmi et al., 2024; Vidarshika et al., 2025), trust did not decline. Students may have valued the agent for its pedagogical support than its convenience, a pattern consistent with the distinction between destructive and critical trust.

Reflective writing further supports this interpretation. Cognitive Depth was stronger, with half reaching Level 2 or above, indicating reasoning behind revisions rather than task description. Human-AI Synergy and Scope of Application were weaker. Nearly half showed no clear evidence of meaningful human-AI interaction, and most did not explain transfer to other contexts. Thus, the agent appeared more effective in supporting immediate reasoning than in fostering consistent human-AI co-construction or broader transfer. Future designs may explore more explicit prompts to evaluate AI guidance and transfer learning across contexts.

Overall, Socratic questioning may reshape the trust-reliance relationship by supporting reflective, selective trust rather than increasing dependence on AI-generated answers. However, the small matched sample and lack of a control group preclude causal claims. Trust and reliance were self-reported, critical trust was inferred rather than directly measured, and the reflection did not explicitly elicit it from the agent. Future research is suggested to use larger samples, additional comparison groups, chat logs analysis, and more direct measures of critical trust. Within these limitations, the CT-SQAI Agent showed potential to improve CT performance and support cognitive engagement without increasing reliance, suggesting that Socratic questioning may reshape not only how much learners trust AI, but how they trust it.

## Acknowledgements

This research is supported by a grant from The Education University of Hong Kong (RG 45/2025-2026R) and Scholarship of Teaching and Learning from The Education University of Hong Kong (02A09).